\documentclass[
aip, jap, 
reprint,
]{revtex4-1}

\usepackage{amsmath}

\usepackage{graphicx}% Include figure files
\usepackage{dcolumn}% Align table columns on decimal point
\usepackage{bm}% bold math
\usepackage[utf8]{inputenc}
\usepackage[T1]{fontenc}
\usepackage{mathptmx}
\usepackage{etoolbox}

\usepackage{siunitx}

\makeatletter
\def\@email#1#2{%
 \endgroup
 \patchcmd{\titleblock@produce}
  {\frontmatter@RRAPformat}
  {\frontmatter@RRAPformat{\produce@RRAP{*#1\href{mailto:#2}{#2}}}\frontmatter@RRAPformat}
  {}{}
}%
\makeatother
\begin{document}

%\preprint{AIP/123-QED}

\title[]{First-principles analysis of transverse electron
distributions in field emission from graphene nanoribbon edges}
% Force line breaks with \\
\author{Soichiro Tsujino}
\email{soichiro.tsujino@psi.ch.}
\affiliation{ 
Paul Scherrer Institute, Villigen PSI, CH-5232 Switzerland%\\This line break forced with \textbackslash\textbackslash
}%
\affiliation{Research Laboratory for Electronics, Shizuoka University, Hamamatsu, Shizuoka, Japan.}%Lines break automatically or can be forced with \\
% \author{B. Author}%
% \email{Second.Author@institution.edu.}
\author{Soheil Hajibaba}
\affiliation{
Paul Scherrer Institute, Villigen PSI, CH-5232 Switzerland%\\This line break forced with \textbackslash\textbackslash
}%
\affiliation{Universit\"at Z\"urich, 8057 Z\"urich, Switzerland}

% \author{C. Author}
%  \homepage{http://www.Second.institution.edu/~Charlie.Author.}
% \affiliation{%
% Second institution and/or address%\\This line break forced% with \\
% }%

\date{\today}% It is always \today, today,
             %  but any date may be explicitly specified

\begin{abstract}
We investigate the electronic states and field-emission properties of bare zigzag and armchair graphene nanoribbons using density-functional theory. By matching the calculated Kohn--Sham wavefunctions to outgoing Airy-wave solutions and constructing the outgoing density operator for equilibrium electronic occupations, we examine the spatial and momentum distributions and propagation characteristics of the emitted electrons. The emitting states near the Fermi level are $\sigma$-like and localized near the zigzag edge, whereas they are predominantly $\pi$-like and extend into the nanoribbon plane. Their contributions to field emission depend on both momentum-dependent emission coupling and electronic occupation. The calculated electron density profiles normal to the graphene plane at the outer classical turning plane are approximately seven times as wide as those estimated from projected hydrogenic $2p$ orbitals, with correspondingly narrower transverse momentum distributions. Using a localized, Wannier-like representation of the outgoing density operator, we further examine the distinct propagation characteristics perpendicular to the graphene plane and along the electron-emitting edge. The zigzag edge nanoribbon exhibits weaker transverse spreading and a substantially narrower energy distribution than the armchair edge nanoribbon. These results provide a microscopic basis for understanding the spatial, momentum, and energy distributions of electrons emitted from two-dimensional film edges.
\end{abstract}

\maketitle

\section{Introduction}\label{sec:intro}

Cold field-emission cathodes provide high-brightness electron beams by combining a small effective source size with a high emission current density. The strong energy dependence of tunneling through the surface barrier favors occupied states near the Fermi level, yielding a narrow energy distribution under suitable operating conditions. Equally important for electron-beam applications are the transverse momentum distribution, angular divergence, and spatial coherence of the emitted electrons. These properties depend on both the microscopic emitting states and the electrostatic field around the cathode. In particular, the transverse momentum spread limits the possible localization of an electron wavefunction through the uncertainty relation, whereas its subsequent propagation is also affected by electrostatic focusing or defocusing.\cite{young1959, shimoyama1984, Kruit2006, jensen2017, hawkes2018, Tsujino2018}

In previous work, we examined the transverse structure and propagation of electrons emitted from nanometer-scale hemispheroidal emitters and from a two-dimensional (2D) film-edge model.\cite{Tsujino2026} 
We considered the 2D film-edge model because The latter was motivated by the fact that the atomically sharp edges of graphene are advantageous for field emission owing to the strong geometrical enhancement of the local electric field,\cite{Gao2022}
although field emission from the graphene surface away from the edges can also be enhanced by vacancy-induced dangling-bond states\cite{Araidai2004} or by the formation of surface protrusions.\cite{Xu2026}
The aim was to inestigate the transverse structure of electrons emitted from a 2D-film edge and their propagation under acceleration in a spatially varying electric field. 
For this purpose, we employed a simplified electrostatic model, combining the finite-element electrostatic calculations, transverse filtering by the spatially varying tunneling probability and paraxial electron propagation in the extraction field. 
The initial transverse electron wavefunction was represented phenomenologically by an atomic $\pi$-like orbital, with a node in the atomic plane. The emitting electronic states were assumed to lie near the $\Gamma$ point of the one-dimensional Brillouin zone defined by the periodicity along the edge. 

Although useful for analyzing propagation, these assumptions did not establish which electronic states actually contribute to field emission from a graphene edge or how their microscopic spatial and phase structures determine the outgoing electronic states in vacuum.
The present study therefore aims to answer three related questions:
(i) Which microscopic electronic states contribute to graphene-edge field emission, in particular, how do the orbital symmetry, spatial localization, and electronic occupation of these states depend on the edge geometry?
(ii) How do the spatial and phase structures of the initial electronic states determine the outgoing electron wavefunctions in vacuum? This requires retaining the complex wavefunctions and their momentum components rather than prescribing
an atomic-orbital profile.
(iii) How do the outgoing electronic states determine the spatial and momentum distributions of the emitted electrons and their propagation in the extraction field? Of particular interest are the differences in transverse spreading perpendicular to the graphene plane and along the emitting edge.

The first question has important precedents.
Time-dependent density-functional theory (TDDFT) calculations by Tada and Watanabe\cite{Tada2002} established that dangling-bond states of clean graphitic edges contribute strongly to field emission and that hydrogen termination can suppress their contribution.
Araidai, Nakamura, and Watanabe\cite{Araidai2004} subsequently identified the $\sigma$ character of the relevant dangling-bond emission from bare zigzag edges.
Huang \emph{et al.}\cite{huang2005} calculated band- and crystal-momentum-resolved field-emission currents from nanographite ribbons and found that off-zone-center $\pi$ states can dominate the emission owing to the symmetry of their wavefunctions. More recently, Lepetit investigated the field-emission currents, energy distributions, and emission patterns of a graphene blade using a multidimensional quantum mechanical model.\cite{Lepetit2023}
Thus, neither proximity to the Fermi level nor proximity to the one-dimensional zone center alone determines the contribution of a state to field emission. The orbital symmetry, vacuum amplitude, transverse momentum distribution, and electronic occupation need to be considered.
Furthermore, the magnetic properties of zigzag GNRs have been extensively investigated using first-principles calculations.\cite{Son2006, Pisani2007} For bare zigzag edges, the unsaturated $\sigma$ dangling bonds provide an additional contribution to the edge magnetism, distinct from that of the $\pi$-derived edge states.\cite{Song2010, Zhang2014, Ugartemendia2022} The magnetic and electronic properties of zigzag GNRs can also be modified by an electric field applied
across the ribbon.\cite{Son2006HalfMetal}

Experiments likewise indicate that different graphene-edge preparations can produce markedly different field-emission patterns, including distributions with and without a central intensity minimum.\cite{yamaguchi2011edge, yokoyama2016symmetry, diehl2020clean} Such patterns are consistent with different transverse orbital symmetries, although it is difficult to identify the microscopic emitting state from an intensity pattern alone.

To address these questions, we employ narrow graphene nanoribbons (GNRs) as computationally tractable models of graphene edges and calculate the electronic bands and complex Kohn--Sham (KS) wavefunctions of ideal bare zigzag- and armchair-edge GNRs using density-functional theory (DFT).
By matching the Fourier components of the calculated KS wavefunctions in the vacuum region to outgoing Airy-wave solutions, we obtain the outgoing wavefunctions associated with the individual Bloch states.
We then construct the outgoing density operator from these wavefunctions, taking into account the equilibrium electronic occupations of the initial states.
This enables us to investigate the spatial and momentum distributions of the emitted electrons at the outer classical turning plane and their subsequent propagation in the extraction field. We also examine the momentum-resolved field-emission strengths and the energy distributions of the emitted electrons.
Although the dependence of the electronic band gap of GNRs on their width, edge geometry, and chemical termination has been extensively investigated,\cite{Son2006,Han2007,Raza2011} more direct relevance to field emission are the energies and spatial structures of the occupied electronic states and their extension into vacuum.

The DFT calculations reveal that the electronic states contributing to field emission from the two edge geometries have distinct orbital characters: a spin-polarized, $\sigma$-like dangling-bond state localized near the bare zigzag edge and a $\pi$-like state extending into the bare armchair GNR. 
Additional spin-unpolarized calculations reveal that the weakly dispersive $\sigma$-like state localized near the emitting edge also exists without spin polarization under the applied extraction field.
For the armchair GNR, the momentum-resolved field-emission strengths further demonstrate the importance of both wavefunction-dependent emission coupling and electronic occupation in determining the dominant emitting states. The vertical electron density profiles at the outer classical turning plane are substantially broader than those estimated from the projected hydrogenic $2p$ orbitals employed in our earlier model.
Correspondingly, the calculated vertical momentum distributions are substantially narrower than those of the projected atomic orbitals. The zigzag GNR also exhibits a narrower emission-weighted energy distribution and weaker transverse spreading than the armchair GNR.

Along the electron-emitting edge, the periodicity of the initial Bloch wavefunctions imposes a momentum selection on the emitted electrons through the conservation of crystal momentum modulo a reciprocal lattice vector. To analyze the spatial structure and propagation along the emitting edge, we introduce a localized, Wannier-like representation of the outgoing density operator. 
The resulting electron density in vacuum is obtained as an incoherent sum of the probability densities of these localized outgoing states. 
This representation allows us to investigate the propagation of representative localized outgoing states along the emitting edge, in addition to the transverse spreading of the electron distribution perpendicular to the graphene plane. 
It also provides a connection to our earlier models, in which localized single-electron wavepackets were employed as the elementary emission functions.\cite{Tsujino2018,Tsujino2026}

Sec.~II describes the DFT calculations, the
construction of the outgoing density operator,
and the evaluation of the field-emission strengths
and transverse propagation characteristics.
Sec.~III presents the calculated electronic
states, self-consistent vacuum potentials, spatial
and momentum distributions of the emitted electrons,
momentum-resolved field-emission strengths, and
transverse propagation and energy distribution
characteristics.
Sec.~IV summarizes the results and discusses
possible extensions of the present study.

\section{Computational and theoretical methods}
\label{sec:methods}

\begin{figure}[t]
\centering
\includegraphics[width=\columnwidth]{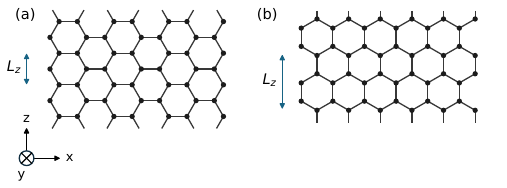}
\caption{Atomic structures of the bare graphene nanoribbons:
(a) zigzag and (b) armchair. The graphene sheet lies in the
$xz$ plane, with finite ribbon width along $x$ and periodicity
along $z$; the arrows indicate the corresponding periods $L_z$.
The emitting edge is on the left, and electron extraction is
toward negative $x$. Carbon atoms are represented by filled circles.}
\label{fig:gnr_geometry}
\end{figure}

\subsection{GNRs and electronic structure}
\label{sec:dft}

We considered bare zigzag and armchair GNRs with 14 and 24 carbon atoms per periodic cell, respectively [Fig.~1]. The GNRs lie parallel to the $xz$ plane and extend periodically in the $z$ direction, with the $y$ direction normal to the graphene plane. The supercell dimension in $y$ is 16.0~\AA\ for both GNRs. The electron-emitting carbon edge is located at $x_C=8.0$~\AA, and the GNR plane is located at $y_C=8.0$~\AA. We define the outward distance from the emitting edge as $d=x_C-x$ and the transverse coordinate as
$u=y-y_C$. The extraction direction is along $-x$.

Electronic-structure calculations were carried out with Quantum ESPRESSO 7.6~\cite{QE2009,QE2017} using the Perdew--Burke--Ernzerhof exchange--correlation functional~\cite{PBE1996} and the optimized norm-conserving Vanderbilt (ONCV) carbon pseudopotential %(\texttt{C\_ONCV\_PBE\_PD04.upf})
.\cite{Hamann2013}
For each GNR, the same atomic geometry and computational parameters were used for the calculations at nominal extraction fields of 0 and 5~GV/m. The extraction field was applied using a sawtooth potential with a dipole correction in the vacuum region. 

The zigzag GNR was treated using collinear spin polarization, with oppositely aligned initial magnetic moments on the two edges, whereas the armchair GNR was treated without spin polarization.

For comparison, spin-unpolarized calculations were also performed for the bare zigzag GNR at nominal extraction fields of 0 and 5~GV/m, using the same atomic geometry and computational parameters as in the corresponding spin-polarized calculations.

The self-consistent calculations used plane-wave and charge-density cutoffs of 120 and 480~Ry, respectively, and Marzari--Vanderbilt cold smearing~\cite{Marzari1999} with a width of 0.001~Ry. The self-consistency convergence threshold was $10^{-8}$~Ry. The Brillouin zone was sampled on a $\Gamma$-centered $1\times1\times161$ $k$-point mesh along the periodic ribbon direction. The band dispersions were evaluated at 101 $k$ points from $\Gamma$ to the one-dimensional Brillouin-zone boundary, except for the armchair GNR at 5~GV/m, for which the band energies obtained from the self-consistent calculation were used.

For the real-space analysis at 5~GV/m, we selected the $\Gamma$-point spin-down band~29 of the zigzag GNR and band~47 of the armchair GNR, marked as red in Fig.~\ref{fig:barebands}.
Both states lie a few meV below their respective Fermi levels $E_F$. The zigzag state has even, $\sigma$-like transverse character, whereas the armchair state has odd, $\pi$-like transverse character, as shown below. We used the complex Kohn--Sham (KS) wavefunctions of these states to analyze transverse wavefunction propagation.

\subsection{Self-consistent vacuum potential and transverse variation}
\label{sec:potentials}

We obtained the local KS potential $V_{\mathrm{KS}}(x,y,z)$ from the self-consistent DFT calculations, using the spin-down potential
for bare zigzag and the spin-unpolarized potential for bare armchair. The applied external field is included in the calculated potential. No separate image-charge correction was introduced.

To characterize the vacuum barrier, we calculated the KS potential averaged over the direction perpendicular to the graphene plane ($y$), as
well as the potential averaged over both $y$ and the periodic ribbon direction ($z$). We also evaluated the variation of the $y$-averaged potential along the ribbon edge using its 10th and 90th percentiles over $z$. Two-dimensional potential distributions were obtained by averaging over $z$ alone. 

For the wavefunction propagation calculations, we define the longitudinal reference potential relative to the energy $E_i$ of the selected
electronic state as 
\begin{equation}
U_{0,i}(x)=
\left\langle V_{\mathrm{KS}}(x,y,z)
\right\rangle_{yz}-E_i,
\label{eq:U0}
\end{equation}
and its transverse variation as
\begin{equation}
\delta U_i(x,u)=
\left\langle
V_{\mathrm{KS}}(x,y_{\mathrm C}+u,z)
\right\rangle_z
-\left\langle V_{\mathrm{KS}}(x,y,z)
\right\rangle_{yz},
\label{eq:deltaU}
\end{equation}
where $u=y-y_{\mathrm C}$ and the subscripts denote the directions of spatial averaging. Thus, $U_{0,i}(x)$ describes the longitudinal reference barrier, while $\delta U_i(x,u)$ accounts for its variation perpendicular to the graphene plane.

\subsection{Amplitude matching of DFT orbitals to outgoing vacuum wavefunctions}
\label{sec:airy_matching}

To describe the wavefunctions of electrons field-emitted from graphene edges, we adopt an approach similar to that of Ref.~\onlinecite{huang2005}, treating the vacuum region as an outgoing-wave boundary-value problem for the stationary Schr\"odinger equation.
The KS wavefunction provides the boundary amplitude at a matching plane $x=x_B$ within the classically forbidden region. In the present case, the electron potential energy in vacuum decreases approximately linearly with increasing distance from the graphene edge along the GNR plane. We therefore describe the vacuum-side wavefunction using a linear combination of Airy functions that represents an outgoing solution in a linear potential and exhibits evanescent behavior within the classically forbidden region. 
By calculating the resulting transverse wavefunction distributions at
the outer classical turning plane for different choices of $x_B$, we assess the sensitivity of this approximation to the choice of matching plane.

In our model, the electron emitting edge is located at $x=x_C=8$~\AA, and electrons are emitted toward decreasing $x$. We define $u=y-y_C$ as the coordinate normal to the GNR plane. For each GNR, the effective KS field $F_{\mathrm{KS}}$ is determined from a linear fit to the $yz$-averaged KS potential over $3\le x\le4$~\AA. The vacuum potential is extrapolated toward decreasing $x$ as
\begin{equation}
 U_{\mathrm{lin}}(x)-E_F  =eF_{\mathrm{KS}}(x-x_t^F),
 \label{eq:airy_linear}
\end{equation}
where $e$ is the elementary charge and $x_t^F$ is the outer
turning position for an electron at $E_F$ with vanishing transverse kinetic energy. 
The extrapolation avoids the artificial reversal of the sawtooth potential at $x\lesssim2$~\AA\ in the periodic DFT calculation. The $E_F$-referenced turning plane serves as a common comparison plane; it does not generally coincide with the turning point of each Fourier channel. The same extrapolated potential is used for all choices of $x_B$.

The electron motion in the extrapolated vacuum ($x < x_c$) is modeled by
\begin{equation}
 \left[-\alpha(\partial_x^2+\partial_u^2+\partial_z^2)
 +U_{\mathrm{lin}}(x)-E_n(k_z)\right]
 \Phi_{n k_z}(x,u,z)=0,
 \label{eq:airy_vacuum_equation}
\end{equation}
where $\alpha=\hbar^2/(2m_e)=3.80998$~eV\,\AA$^2$ and $E_n(k_z)$ is the energy of the corresponding DFT Bloch state.

To obtain the outgoing solution of Eq.~\eqref{eq:airy_vacuum_equation},
we decompose the DFT-calculated wavefunction at $x=x_B$ into transverse and longitudinal Fourier components
\begin{equation}
 \psi_{n k_z}^{\mathrm{DFT}}(x_B,u,z)
 =\sum_m\int\frac{dk_y}{2\pi}\,
 C_{nm}(x_B,k_y;k_z)
 e^{i k_yu+iK_z^{(m)}z},
 \label{eq:kz_reciprocal_orders}
\end{equation}
where $K_z^{(m)}=k_z+mG_z$, $G_z=2\pi/L_z$, $L_z$ is the periodic length of the GNR along the emitting edge, and $m$ is an integer. The Fourier wave number $k_y$ is normal to the GNR plane. We retain $m=0,\pm1$ in the numerical calculation, and use zero-padding of the transverse real-space grid to reduce Fourier wraparound. For each Fourier component, the outgoing solution is written as
\begin{equation}
 \widetilde\Phi_{nm}(x,k_y;k_z)
 =A_{nm}(k_y,k_z;x_B)
 H_{\mathrm{out}}[\xi_{nm}(x,k_y;k_z)],
 \label{eq:airy_amp_match}
\end{equation}
with the amplitude fixed by the DFT Fourier component at $x_B$:
\begin{equation}
 A_{nm}(k_y,k_z;x_B)
 =\frac{C_{nm}(x_B,k_y;k_z)}
 {H_{\mathrm{out}}[\xi_{nm}(x_B,k_y;k_z)]}.
 \label{eq:airy_matching_kz}
\end{equation}
Here the outgoing Airy combination is
\begin{equation}
 H_{\mathrm{out}}(\xi)=\operatorname{Bi}(\xi)
 +i\operatorname{Ai}(\xi),
 \label{eq:airy_outgoing}
\end{equation}
and the dimensionless Airy argument is
\begin{equation}
 \xi_{nm}(x,k_y;k_z)
 =\frac{U_{\mathrm{lin}}(x)-E_n(k_z)
 +\alpha[k_y^2+(K_z^{(m)})^2]}
 {eF_{\mathrm{KS}}\ell},
 \label{eq:airy_argument_kz}
\end{equation}
where $\ell=[\alpha/(eF_{\mathrm{KS}})]^{1/3}$.
Unlike the leading-order Wentzel--Kramers--Brillouin (WKB) approximation,\cite{LandauLifshitz1977} the Airy solution remains regular at the turning point of each Fourier channel. The amplitude-matching condition preserves the complex DFT Fourier coefficients at $x_B$ but does not impose equality of their normal derivatives.
We note that the two boundary conditions for the vacuum wavefunction are provided by the complex KS wavefunction amplitude at the matching plane $x_B$ and the outgoing-wave condition in the far vacuum.

The outgoing vacuum wavefunction associated with the KS eigenstate of band $n$ and Bloch momentum $k_z$ is then obtained as
\begin{equation}
\begin{split}
 \Phi_{nk_z}(x,u,z)
 ={}&
 \sum_{m=-1}^{1}\int\!\frac{dk_y}{2\pi}\,
 \widetilde\Phi_{nm}(x,k_y;k_z)
 e^{ik_yu+iK_z^{(m)}z}\\
 ={}&
 \sum_{m=-1}^{1}\int\!\frac{dk_y}{2\pi}\,
 A_{nm}(k_y,k_z;x_B)\\
 &\quad\times H_{\mathrm{out}}
 [\xi_{nm}(x,k_y;k_z)]\,
 e^{ik_yu+iK_z^{(m)}z},
\end{split}
\label{eq:outgoing_bloch_state}
\end{equation}
for $x<x_B$. In the following, the Airy-wave calculations use a matching plane at $x_B=6.0$~\AA.

\subsection{Density-matrix formulation and localized emission wavepackets}
\label{sec:coherent_kz_wavepacket}

For an electron ensemble with Fermi--Dirac occupations, the one-electron density operator is
\begin{equation}
 \hat{\rho}_{\mathrm{in}}
 =
 \sum_{n,k_z} f_{\mathrm{FD}}[E_n(k_z),T]\,
 |\psi_{nk_z}^{\mathrm{DFT}}\rangle
 \langle\psi_{nk_z}^{\mathrm{DFT}}|,
 \label{eq:rho_in}
\end{equation}
where $n$ includes the spin index and
\begin{equation}
 f_{\mathrm{FD}}(E,T)=
 \left[1+\exp\!\left(\frac{E-E_F}{k_{\mathrm B}T}\right)\right]^{-1}
 \label{eq:wavepacket_occupation}
\end{equation}
is the Fermi--Dirac function.

The amplitude-matching procedure in Sec.~\ref{sec:airy_matching} defines a linear emission operator $\hat{\mathcal T}$ through Eq.~\eqref{eq:outgoing_bloch_state}. It maps each KS eigenstate to its corresponding outgoing vacuum state,
\begin{equation}
 |\Phi_{nk_z}\rangle
 =
 \hat{\mathcal T}|\psi_{nk_z}^{\mathrm{DFT}}\rangle.
 \label{eq:emission_operator}
\end{equation}
The outgoing density operator is
\begin{equation}
\begin{split}
 \hat{\rho}_{\mathrm{out}}
 &=
 \hat{\mathcal T}\hat{\rho}_{\mathrm{in}}
 \hat{\mathcal T}^{\dagger}\\
 &=
 \sum_{n,k_z} f_{\mathrm{FD}}[E_n(k_z),T]\,
 |\Phi_{nk_z}\rangle\langle\Phi_{nk_z}|.
\end{split}
\label{eq:rho_out}
\end{equation}
We use the density operators without unit-trace normalization.

The Bloch-state representation describes the momentum-resolved emission coupling. To examine the spatial structure and propagation of the emitted electrons, we construct Wannier-like functions on a uniform mesh of $N$ Bloch wave numbers,\cite{wannier1937,Marzari2012}
\begin{equation}
 |W_{n,\ell}\rangle
 =
 \frac{1}{\sqrt{N}}
 \sum_{k_z} e^{-ik_zR_\ell}
 |\psi_{nk_z}^{\mathrm{DFT}}\rangle,
 \label{eq:wannier}
\end{equation}
where $R_\ell=\ell L_z$, $L_z$ is the primitive edge-cell length, and $\ell=0,\ldots,N-1$. The corresponding occupation-weighted localized outgoing states are
\begin{equation}
\begin{split}
 |w_{n,\ell}^{(+)}\rangle
 &=
 \hat{\mathcal T}\sqrt{\hat{\rho}_{\mathrm{in}}}
 |W_{n,\ell}\rangle\\
 &=
 \frac{1}{\sqrt{N}}
 \sum_{k_z} \sqrt{f_{\mathrm{FD}}[E_n(k_z),T]}\,
 e^{-ik_zR_\ell}|\Phi_{nk_z}\rangle.
\end{split}
\label{eq:localized_discrete}
\end{equation}
On the full mesh, summing $|W_{n,\ell}\rangle\langle W_{n,\ell}|$ over the bands and all $N$ cell positions gives the identity on the corresponding Bloch subspace. The outgoing density operator can therefore also be written as
\begin{equation}
 \hat{\rho}_{\mathrm{out}}
 =
 \sum_{n,\ell}|w_{n,\ell}^{(+)}\rangle
 \langle w_{n,\ell}^{(+)}|.
 \label{eq:rho_out_wannier}
\end{equation}
The sum over all cell positions recovers the incoherent Bloch-state ensemble of Eq.~\eqref{eq:rho_out}.

At a transverse plane at or beyond the outer classical turning plane ($x\leq x_t^F$), the electron density is
\begin{equation}
\begin{split}
 I(x,u,z)
 &=\langle\mathbf r|\hat{\rho}_{\mathrm{out}}|\mathbf r\rangle\\
 &=\sum_{n,k_z} f_{\mathrm{FD}}[E_n(k_z),T]\,
   |\Phi_{nk_z}(x,u,z)|^2\\
 &=\sum_{n,\ell}|w_{n,\ell}^{(+)}(x,u,z)|^2,
\end{split}
\label{eq:emission_intensity}
\end{equation}
where $\mathbf r=(x,u,z)$. The ensemble density is invariant under changes in the Bloch phases. The spatial structure of an individual localized outgoing state depends on the chosen Bloch gauge.

The discrete $k_z$ mesh follows the DFT sampling,
\begin{equation}
 k_{z,j}=\frac{2\pi j}{NL_z},
 \label{eq:kz_sampling}
\end{equation}
where $N=161$ and $j$ is an integer. This spacing gives the localized
outgoing state a real-space repeat length of $NL_z$, spanning 161
primitive edge cells. We evaluate the along-edge moments over one
repeat centered at $z_0$, using the interval
$z_0-NL_z/2\leq z<z_0+NL_z/2$.

For the numerical calculations below, we use $T=300$~K and retain $j=-32,\ldots,32$, with spin-down band~29 for the bare zigzag GNR and band~47 for the bare armchair GNR. Omitted mesh points carry zero weight in the numerical sums. The operator expressions use supercell-normalized Bloch kets. With the primitive-cell-normalized Fourier coefficients used in the calculations, the corresponding weights are $f_{\mathrm{FD}}/N$ in the density sum and $\sqrt{f_{\mathrm{FD}}}/N$ in the localized-state amplitude.

\subsection{Field emission strength, transverse widths,
and effective wavefront radii}
\label{sec:wavepacket_moments}

The probability-current density associated with the outgoing density operator is given by\cite{LandauLifshitz1977,Frensley1990}
\begin{equation}
 \mathbf j(\mathbf r)
 =
 \frac{\hbar}{m_e}
 \operatorname{Im}
 \left[
 \nabla_{\mathbf r}
 \rho_{\mathrm{out}}(\mathbf r,\mathbf r')
 \right]_{\mathbf r'=\mathbf r},
 \label{eq:outgoing_current}
\end{equation}
where
$\rho_{\mathrm{out}}(\mathbf r,\mathbf r')
=\langle\mathbf r|\hat{\rho}_{\mathrm{out}}
|\mathbf r'\rangle$.

For each Fourier component $(n,m,k_y,k_z)$,
the magnitude of the outgoing probability-current
density before occupation weighting is given by
\begin{equation}
 |j_{x,nm}(k_y,k_z)|
 =
 \frac{\hbar}{\pi m_e\ell}
 |A_{nm}(k_y,k_z;x_B)|^2,
 \label{eq:airy_flux_kz}
\end{equation}
using the normalization of the outgoing Airy
solution in Eq.~\eqref{eq:airy_outgoing}
and the Airy-function Wronskian identity.
Integration over the transverse coordinate $u$
and averaging over one edge unit cell along $z$
yield the field-emission strength of band $n$
at a given Bloch momentum $k_z$,
\begin{equation}
 \mathcal J_n(k_z)
 =
 \frac{\hbar}{\pi m_e\ell}
 \sum_{m=-1}^{1}
 \int\frac{dk_y}{2\pi}
 |A_{nm}(k_y,k_z;x_B)|^2.
 \label{eq:airy_integrated_kz}
\end{equation}
According to Eq.~\eqref{eq:rho_out}, the
contribution of this Bloch state to the outgoing
electron flux is weighted by its electronic
occupation, yielding the occupation-weighted
emission strength
$f_{\mathrm{FD}}[E_n(k_z),T]\mathcal J_n(k_z)$.

At outward distance $\eta=x_C-x$, we restrict the outgoing density matrix to the transverse plane at $x$:
\begin{equation}
\begin{aligned}
\rho_\eta(u,z;u',z')
&=\langle x,u,z \mid \hat{\rho}_{\mathrm{out}} \mid x,u',z' \rangle\\
&=\rho_{\mathrm{out}}(x,u,z;x,u',z').
\end{aligned}
\label{eq:transverse_density_matrix}
\end{equation}
The diagonal gives the electron density on the plane, from which we obtain the two marginal distributions:
\begin{align}
I(u,z;\eta) &= \rho_\eta(u,z;u,z),
\label{eq:packet_probability_density}\\
P_u(u;\eta) &= \int_{\mathcal I_z} I(u,z;\eta)\,dz,
\label{eq:packet_vertical_marginal}\\
P_z(z;\eta) &= \int_{\mathcal I_u} I(u,z;\eta)\,du.
\label{eq:packet_horizontal_marginal}
\end{align}
For the equilibrium density, $\mathcal I_z$ spans one primitive edge unit cell and $\mathcal I_u$ is the converged integration interval normal to the GNR plane. The resulting equilibrium $P_z$ is periodic along the edge. To define a finite along-edge width, we evaluate $P_z$ for a localized outgoing state.

For comparison with the wavefunction-amplitude
widths used in Ref.~\onlinecite{Tsujino2018},
we define the transverse widths $\sigma_q$ as
\begin{equation}
 \begin{split}
 \bar q(\eta)&=
 \frac{\displaystyle\int qP_q(q;\eta)\,dq}
 {\displaystyle\int P_q(q;\eta)\,dq},\\
 \sigma_q^2(\eta)&=
 2\frac{\displaystyle\int
 (q-\bar q)^2P_q(q;\eta)\,dq}
 {\displaystyle\int P_q(q;\eta)\,dq},
 \qquad q=u,z.
 \end{split}
 \label{eq:airy_width}
\end{equation}
For a pure state with a Gaussian wavefunction
amplitude proportional to
$\exp[-(q-\bar q)^2/(2\sigma_q^2)]$,
this definition gives the Gaussian amplitude
width parameter.
More generally, $\sigma_q$ is $\sqrt{2}$ times
the RMS width of the corresponding marginal
electron density distribution.

To characterize the effective wavefront curvature
of the emitted electron beam, we calculate the
transverse probability-current density from
Eq.~\eqref{eq:outgoing_current},
\begin{equation}
 j_q(u,z;\eta)=
 \frac{\hbar}{m_e}
 \operatorname{Im}
 \left[
 \partial_q\rho_\eta(u,z;u',z')
 \right]_{u'=u,z'=z},
 \qquad q=u,z,
 \label{eq:packet_transverse_current}
\end{equation}
where the derivative is taken with respect to
the first spatial argument of the density matrix.

Following the second-moment approach to
wavefront curvature,\cite{Siegman1991}
we define the effective radius of curvature as
\begin{equation}
 R_{\mathrm{eff},q}(\eta)
 =
 \frac{k_{x,F}(\eta)}{Q_q(\eta)},
 \label{eq:packet_effective_radius}
\end{equation}
where
\begin{equation}
 k_{x,F}(\eta)=
 \left[
 \frac{eF_{\mathrm{KS}}(\eta-\eta_t^F)}
 {\alpha}
 \right]^{1/2},
 \qquad \eta>\eta_t^F,
 \label{eq:packet_longitudinal_wavenumber}
\end{equation}
is the longitudinal wave number for an electron
at the Fermi energy with vanishing transverse
kinetic energy.
The quantity $Q_q$ characterizes the correlation
between transverse position and transverse
momentum and is given by
\begin{equation}
 Q_q(\eta)=
 \frac{m_e}{\hbar}
 \frac{\displaystyle\iint_{\mathcal D_q}
 (q-\bar q_{\mathcal D_q})j_q\,du\,dz}
 {\displaystyle\iint_{\mathcal D_q}
 (q-\bar q_{\mathcal D_q})^2 I\,du\,dz},
 \label{eq:packet_current_covariance}
\end{equation}
where $\bar q_{\mathcal D_q}$ is the mean
coordinate evaluated using the electron density
over the integration domain $\mathcal D_q$.
For the periodically extended emitting edge,
the integration domain for the $u$-direction
is $\mathcal D_u=\mathcal I_u\times\mathcal I_z$.

For a pure state with a locally parabolic phase
$k_x(q-\bar q)^2/(2R_q)$,
one obtains $Q_q=k_x/R_q$.
For a mixed state, $R_{\mathrm{eff},q}$
characterizes the correlation between transverse
position and the local mean transverse momentum,
rather than the curvature of a uniquely
defined phase front.

We evaluate the RMS transverse wave number from the density matrix as\cite{LandauLifshitz1977}
\begin{equation}
 k_{q,\mathrm{rms}}^2=
 \frac{
 \displaystyle\iint_{\mathcal D_q}
 \left[
 \partial_q\partial_{q'}
 \rho_\eta(u,z;u',z')
 \right]_{u'=u,z'=z}\,du\,dz
 }{
 \displaystyle\iint_{\mathcal D_q}
 I(u,z;\eta)\,du\,dz
 }.
 \label{eq:packet_paraxiality}
\end{equation}
The effective radii are reported only when $Q_q>0$ and the RMS transverse wave number satisfies the paraxiality condition $k_{q,\mathrm{rms}}/k_{x,F}<0.5$. For a spatially restricted electron beam, the evaluation of $\sigma_z$ and $R_{\mathrm{eff},z}$ additionally requires convergence with respect to the longitudinal integration window.

\section{Results}\label{sec:results}

\subsection{Selected near-Fermi states and orbital symmetry}
\label{sec:result_bands}

\begin{figure}[t]
\centering
\includegraphics[width=0.4\textwidth]
{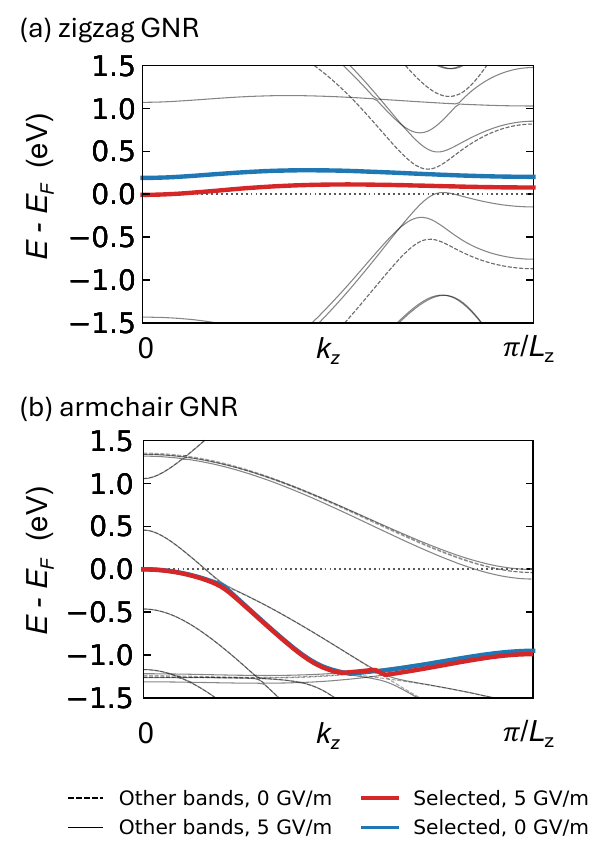}
\caption{
Band structures of bare zigzag and armchair GNRs calculated using ONCV pseudopotentials. (a) Zigzag-edge GNR at 0 and 5~GV/m. (b) Armchair-edge GNR at 0 and 5~GV/m. The energies are referenced to the respective self-consistent Fermi levels. The highlighted bands (blue at 0~GV/m and red at 5~GV/m) indicate the states selected for the subsequent wavefunction and wavepacket analysis. The remaining bands are shown by thin dashed and solid curves for 0 and 5~GV/m, respectively.
}
\label{fig:barebands}
\end{figure}

\begin{figure}[t]
\centering
\includegraphics[width=0.95\columnwidth]
{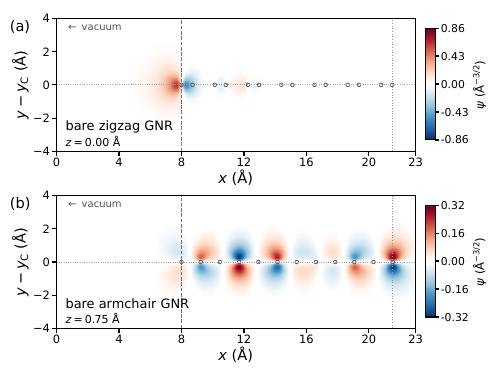}
\caption{
Kohn-Sham (KS) wavefunctions of the selected $\Gamma$-point states within the $y-x$ plane at a nominal extraction field of 5~GV/m: (a) the $\sigma$-like spin-down band~29 of the bare zigzag GNR at $z=0$~\AA, and (b) the $\pi$-like band~47 of the bare armchair GNR at $z=0.75$~\AA. Colour scale shows the signed wavefunction amplitude, which is normalized to unit integrated probability over its simulation cell. The electron-emitting carbon edge is located at $x_{\mathrm C}=8$~\AA, with vacuum extending toward decreasing $x$. The vertical coordinate is measured relative to the graphene plane, $u=y-y_{\mathrm C}$.
Open circles indicate carbon positions projected along the periodic ribbon direction $z$. Dashed and dotted vertical lines mark the emitting and opposite carbon edges, respectively. }
\label{fig:bare_wavefunctions}
\end{figure}

\begin{figure}[t]
\centering
\includegraphics[width=0.48\textwidth]{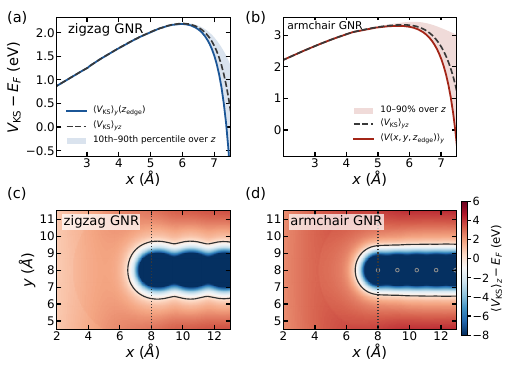}
\caption{
Self-consistent Kohn--Sham (KS) potentials for bare zigzag and armchair GNRs at a nominal extraction field of 5~GV/m. (a,b) Longitudinal KS-potential profiles of the zigzag and armchair GNRs, respectively, relative to their Fermi levels. Solid curves show the potential averaged over $y$ at the periodic plane containing the emitting-edge carbon row. Dashed curves show the average over both $y$ and $z$. The translucent envelopes indicate the 10th--90th percentile range over the sampled $z$ planes at each $x$. (c,d) Two-dimensional KS-potential distributions averaged along $z$ for zigzag and armchair, respectively. The black contour marks where the potential is equal to $E_F$. The vertical dotted line marks the emitting carbon-edge plane at $x=8$~\AA.}
\label{fig:ksbare}
\end{figure}

Figure~\ref{fig:barebands} compares the band structures of the bare zigzag and armchair GNRs at 0~GV/m (dashed curves) and 5~GV/m (solid curves).
For the zigzag GNR, the selected band (spin-down band~29) at $\Gamma$ lies 0.190~eV above $E_F$ at 0~GV/m (blue  curve) and shifts to 7.1~meV below $E_F$ at 5~GV/m (red curve).
For the armchair GNR, the highest occupied band at $\Gamma$ (band~47) lies essentially at $E_F$ at 0~GV/m (blue curve) and 2.87~meV below $E_F$ at 5~GV/m (red curve).

Figures~\ref{fig:bare_wavefunctions}(a) and (b) show the wavefunctions of the selected $\Gamma$-point states at 5~GV/m for the zigzag and armchair GNRs, respectively. The wavefunction of spin-down band~29 of the zigzag GNR [Fig.~\ref{fig:bare_wavefunctions}(a)] is strongly localized around the carbon atom at the emitting edge ($x=x_C=8$~\AA) and extends outward with a $\sigma$-like orbital character, exhibiting even symmetry with respect to reflection across the GNR plane. This is consistent with a dangling-bond-derived edge state, as discussed in earlier first-principles studies of clean graphitic edges.\cite{Tada2002,Araidai2004} In contrast, the wavefunction of band~47 of the armchair GNR [Fig.~\ref{fig:bare_wavefunctions}(b)] is not localized at the emitting edge but extends throughout the ribbon, exhibiting a $\pi$-like orbital character with odd symmetry with respect to the GNR plane.

To examine the energetic preference for spin polarization in the bare zigzag GNR, we also performed spin-unpolarized calculations at the same atomic geometry (Supplementary Sec. S1). The spin-polarized configurations are lower in energy than the corresponding spin-unpolarized configurations by 0.72 and 0.67~eV per primitive cell at nominal extraction fields of 0 and 5~GV/m, respectively (Supplementary Table~S1). These results support the use of the spin-polarized electronic structure in the present field-emission calculations.

Interestingly, the spin-unpolarized calculations also yield weakly dispersive $\sigma$-like dangling-bond states near the Fermi level (Supplementary Fig.~S1). Under the applied extraction field, these states become strongly localized at the respective edges of the ribbon (Supplementary Fig.~S2). The state localized near the emitting edge lies 7.3~meV below the Fermi level at $\Gamma$, similar to the corresponding spin-polarized state. Thus, the existence of such a weakly dispersive $\sigma$-like state near the Fermi level under the extraction field does not require spin polarization.

\subsection{Self-consistent vacuum potential}
\label{sec:results_ksvac}

Figure~\ref{fig:ksbare} shows the self-consistent KS potentials governing the evolution of the outgoing vacuum wavefunctions.
Figure~\ref{fig:ksbare}(a) shows the longitudinal potential profiles of the bare zigzag GNR. The dashed curve shows the $yz$-averaged potential, and the solid curve shows the $y$-averaged potential at the $z$ plane nearest an emitting-edge carbon atom. The latter exhibits a deeper potential near the emitting edge. The shaded envelope denotes the 10th--90th percentile range of the $y$-averaged profiles over the sampled $z$ planes, indicating the spatial variation of the potential along the periodic edge. The potential averaged over $y$ and $z$ is approximately linear in the vacuum region over $3\leq x\leq4$~\AA with a fitted effective electric field of 4.21~GV/m.

Figure~\ref{fig:ksbare}(b) shows the corresponding profiles of the bare armchair GNR. The potential averaged over $y$ and $z$  is also approximately linear over the same interval, with a fitted effective electric field of 3.76~GV/m. At the reference matching plane $x_B=6.0$~\AA, the vacuum barriers relative to the respective Fermi levels are $U_B-E_F=2.1963$~eV for the zigzag GNR and 3.3142~eV for the armchair GNR. The armchair barrier is therefore approximately 1.12~eV higher at this reference plane. These self-consistent vacuum potentials are used to define the linear barriers for the subsequent Airy-wave matching calculations.

Figures~\ref{fig:ksbare}(c) and (d) show the two-dimensional KS-potential distributions averaged along the $z$ direction. These maps reveal transverse potential variations perpendicular to the graphene plane. For the zigzag GNR, the transverse potential near $y=y_C=8$~\AA\ has an approximately parabolic profile within $|y-y_C|\lesssim1.5$~\AA. The local curvature varies with the longitudinal position $x$.
The armchair GNR exhibits smaller transverse potential variations. 

In the earlier two-dimensional film-edge model,\cite{Tsujino2026} transverse variations in the electrostatic potential made the tunneling probability depend on position across the emitting edge. The model represented this effect by a spatial filter that shaped the initial wave packet at the outer turning point. Here, we examine how the transverse KS potential affects the evanescent wavefunction inside the barrier using paraxial real-space propagation (Supplementary Sec.~S2). Starting from the same DFT wavefunction at each matching plane, we compare propagation in the $yz$-averaged KS potential with propagation that also includes the full numerical $z$-averaged transverse correction $\delta U_i(x,u)$. At $x=3.0$~\AA, this correction changes the transverse wavefunction-amplitude width by less than $0.8\%$ for both GNRs across the tested matching planes (Supplementary Table~S2). The transverse KS-potential variation thus has little effect on the evanescent width over the barrier segment tested. The outgoing Airy-wave calculations use a linear extrapolation of the $yz$-averaged KS potential.

\subsection{Transverse electron distributions at the
outer classical turning plane}
\label{sec:result_airy}

\begin{figure}[t]
\centering
\includegraphics[width=\columnwidth]{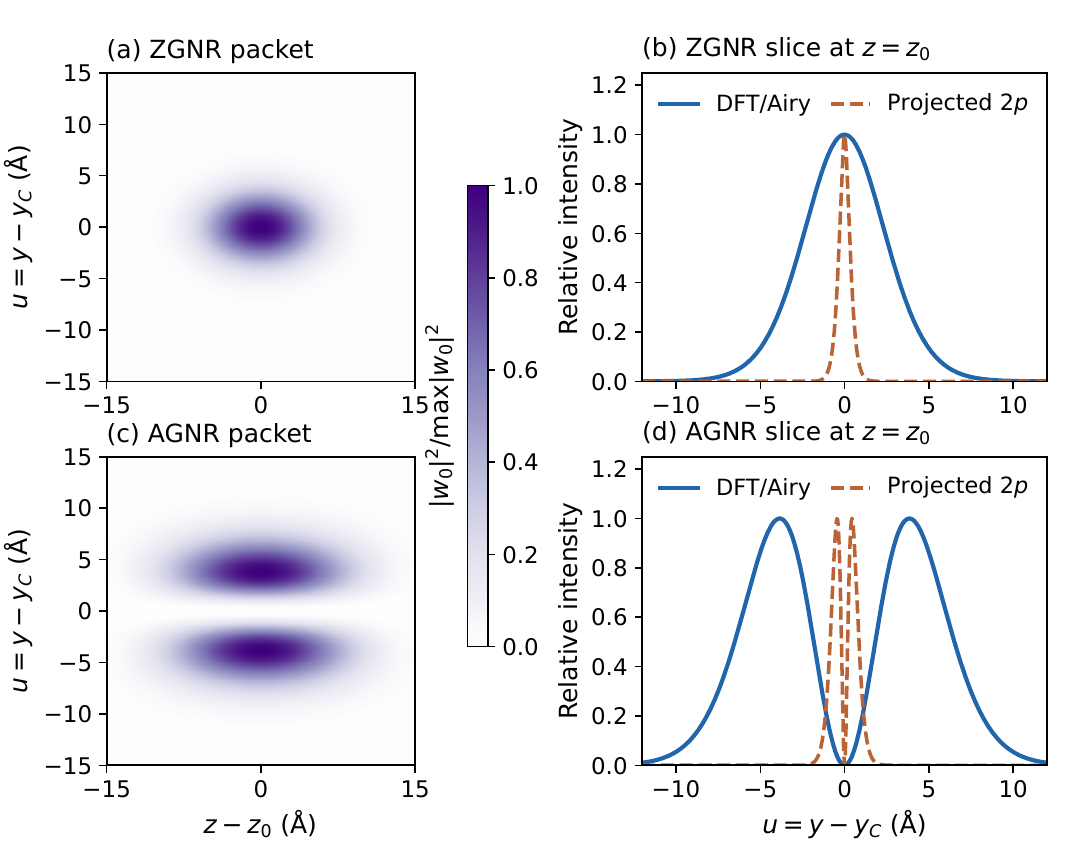}
\caption{
Transverse electron distributions at the Fermi-referenced
outer classical turning planes of bare zigzag and armchair
GNRs at 300~K under a nominal extraction field of 5~GV/m.
(a,c) Two-dimensional intensity distributions of
representative occupation-weighted Wannier-like outgoing
wavepackets centered at an edge unit cell for the zigzag
and armchair GNRs, respectively.
The Bloch phases are fixed using a real $\Gamma$-point
state, parallel transport at positive $k_z$, and
time-reversed matching amplitudes at negative $k_z$.
(b,d) Vertical equilibrium electron density profiles
at $z=z_0$, compared with the corresponding
outward-projected hydrogenic $2p$ reference profiles
evaluated at $v=0$.
Each intensity map and profile is normalized to its
own maximum.
}
\label{fig:airy_turning}
\end{figure}

Figure~\ref{fig:airy_turning} shows the transverse electron distributions at the outer classical turning plane. In our earlier model for a two-dimensional-film edge emitter, the transverse distribution at this plane was represented by a projected hydrogenic orbital.\cite{Tsujino2026} Here, we obtain the spatial distribution from the outgoing density operator constructed from the DFT Bloch states and their Airy-matched vacuum wavefunctions.

Figures~\ref{fig:airy_turning}(a) and (c) show the intensity distributions of occupation-weighted Wannier-like outgoing wavepackets for the zigzag and armchair GNRs, respectively. The distributions are evaluated at the respective outer classical turning planes $x=x_t^F$, corresponding to outward distances $\eta_t^F=7.2$ and 10.8~\AA\ from the carbon-edge plane. The electron density profiles in the direction normal to the GNR plane are obtained from the outgoing density operator at $z=z_0$ are shown in Figs.~\ref{fig:airy_turning}(b) and (d), where $z_0$ corresponds to the longitudinal position of an emitting-edge carbon atom. The amplitude-equivalent widths $\sigma_u$ of these profiles are 3.6 and 7.1~\AA\ for the zigzag and armchair GNRs, respectively. The two-lobe structure of the armchair GNR distribution reflects the predominantly $\pi$-like character of the emitting band and its near-node at the graphene plane.

The sensitivity of the calculated vertical electron density profiles to the position of the Airy matching plane is examined in Supplementary Fig.~S3. When $x_B$ is varied from 5.5 to 6.5~\AA, the vertical widths differ by less than 0.5\% from their respective values at $x_B=6.0$~\AA\ for both GNRs. The normalized profiles also show negligible changes, indicating that the calculated transverse distributions are insensitive to the matching-plane choice within this interval.

For comparison with the atomic-orbital assumption of Ref.~\onlinecite{Tsujino2026}, we show in Figs.~\ref{fig:airy_turning}(b) and (d) reference intensity profiles derived from hydrogenic $2p$ orbitals. These are calculated by projecting the atomic orbitals along the outward emission direction $s=x_C-x\geq0$, while retaining the transverse coordinates $u=y-y_C$ and $v=z-z_0$. With $r_\perp=\sqrt{u^2+v^2}$, $\lambda=2a_{\mathrm B}/Z_{\mathrm{eff}}$, and $Z_{\mathrm{eff}}=3.2$, the resulting amplitudes are 
\begin{equation}
\begin{split}
 h_{\sigma}(u,v)&\propto
 (r_\perp+\lambda)e^{-r_\perp/\lambda},\\
 h_{\pi}(u,v)&\propto
 u r_\perp K_1(r_\perp/\lambda),
\end{split}
\label{eq:hydrogenic}
\end{equation}
where $K_1$ is the modified Bessel function of the
second kind. The $\sigma$-like reference is obtained from the outward-facing lobe of a $2p$ orbital oriented along the emission direction for comparison. The $\pi$-like reference is obtained by projecting a $2p$ orbital oriented normal to the GNR plane along the same direction.

The reference intensity profiles are evaluated at $v=0$, corresponding to the  electron density profiles at $z=z_0$. Their amplitude-equivalent widths are 0.6 and 1.0~\AA, respectively. The DFT-derived electron density profiles are therefore 6.6 and 7.2 times as wide as the corresponding projected atomic-orbital references.
The corresponding vertical momentum distributions are also substantially narrower than those of the projected hydrogenic orbitals (see Supplementary Fig.~S4). The standard deviations of $k_u$ evaluated at $z=z_0$ are 0.2 and 0.3~\AA$^{-1}$ for the zigzag and armchair GNRs, respectively, compared with 1.4 and 2.3~\AA$^{-1}$ for the corresponding projected hydrogenic references. 

For a separate check of the atomic length scale of the selected DFT states, we examine line profiles of the $\Gamma$-point KS wavefunctions through individual carbon atoms at the emitting edge: along $x$ for zigzag band~29 and along $y$ for armchair band~47. The profiles are evaluated at the longitudinal positions of the selected carbon atoms. We calculated each width over a line segment extending 2 \AA to either side of its center. The resulting widths were 0.81 for zigzag GNR and 0.83~\AA for armchair GNR, compared with 0.81~\AA\ for the hydrogenic $2p$ reference.

Thus, although the selected DFT states have local spatial scales comparable to those of hydrogenic $2p$ orbitals, the vertical electron density profiles at the outer turning plane are substantially broader than those obtained from the projected atomic orbitals. This difference demonstrates the importance of accounting for both the microscopic electronic structure and the propagation through the vacuum barrier, rather than estimating the spatial distribution of the emitted electrons directly from the spatial extent of an isolated atomic orbital.

The electron distribution of the armchair GNR discussed above is calculated using band~47, which is the highest occupied band at $\Gamma$ in our DFT calculation. In contrast, Huang \textit{et al.}~\cite{huang2005} reported that, with $E_F$ placed at the valence-band edge, field emission from the $\Gamma$-point state is strongly suppressed owing to the symmetry of the wavefunction. In the present study, we use the Fermi level obtained from the self-consistent DFT calculation under the applied extraction field, without considering its modification by chemical doping or electrostatic gating.

\begin{figure}[t]
\centering
\includegraphics[width=\columnwidth]
{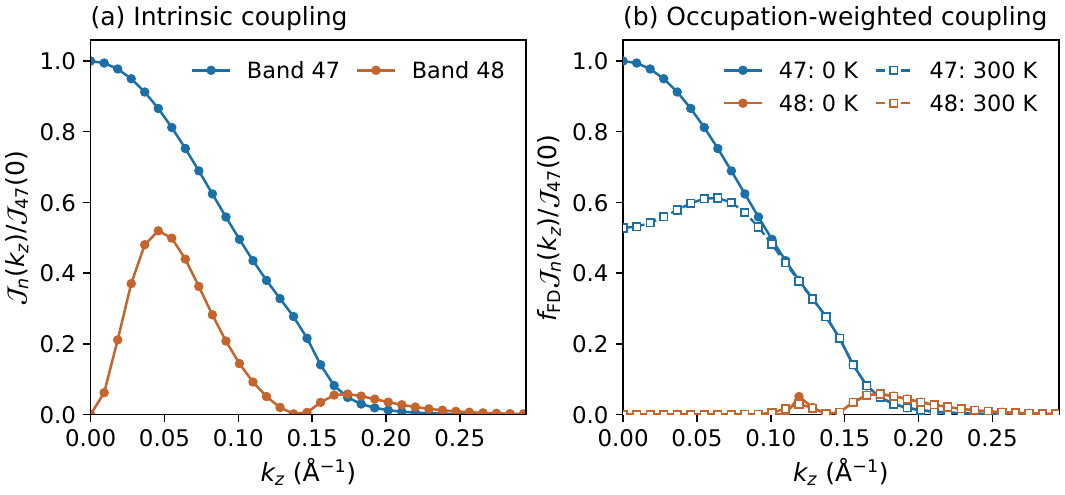}
\caption{
$k_z$-resolved field-emission strengths of bands~47
and 48 of the bare armchair GNR at a nominal
extraction field of 5~GV/m.
(a) Intrinsic field-emission strengths
$\mathcal J_n(k_z)$.
(b) Occupation-weighted field-emission strengths
$f_{\mathrm{FD}}[E_n(k_z),T]\mathcal J_n(k_z)$
at 0 and 300~K.
All emission strengths are normalized to the
intrinsic band-47 $\Gamma$-point value
$\mathcal J_{47}(0)$.
Symbols mark the 33 calculated nonnegative
$k_z$ points; lines are guides to the eye.
The matching plane is located at $x_B=6.0$~\AA,
and the effective extraction field obtained from
the KS potential is 3.76~GV/m.
}
\label{fig:AGNR_kz_Bardeen}
\end{figure}

To clarify the origin of this apparent discrepancy, we examined the $k_z$-resolved field-emission strengths of the armchair GNR and found distinct behaviors for bands~47 and 48, as shown in Fig.~\ref{fig:AGNR_kz_Bardeen}(a). For band~47, $\mathcal J_n(k_z)$ is maximal at $\Gamma$ and decreases to half its maximum at $k_z\simeq0.10$~\AA$^{-1}$. In contrast, emission from band~48 is strongly suppressed at $\Gamma$ and reaches a maximum at $k_z\simeq4.6\times 10^{-2}$~\AA$^{-1}$, with an intrinsic emission strength approximately 52\% of the band-47 $\Gamma$-point value. The latter behavior is qualitatively consistent with the preferential emission from off-zone-center $\pi$ states reported in Ref.~\onlinecite{huang2005}.

Figure~\ref{fig:AGNR_kz_Bardeen}(b) shows the field-emission strengths weighted by the Fermi--Dirac occupation factors at 0 and 300~K. At 300~K, the band-47 state at $\Gamma$, located only 2.9~meV below $E_F$, has an electron occupation of approximately 53\%, whereas states sufficiently far below $E_F$ remain nearly fully occupied. The band-48 emission maximum lies approximately 0.35~eV above $E_F$ and therefore contributes negligibly after occupation weighting. The occupied states of band~48 at larger $k_z$ also exhibit relatively weak emission strengths. Consequently, within the investigated momentum interval $|k_z|\leq0.29$~\AA$^{-1}$, band~47 accounts for approximately 96\% and 95\% of the combined emission strength of bands~47 and 48 at 0 and 300~K, respectively. The calculated emission strengths are only weakly dependent on the matching-plane position over the range $5.5\leq x_B\leq6.5$~\AA.

\subsection{Transverse propagation characteristics}
\label{sec:result_propagation}

\begin{figure}[t]
\centering
\includegraphics[width=\columnwidth]{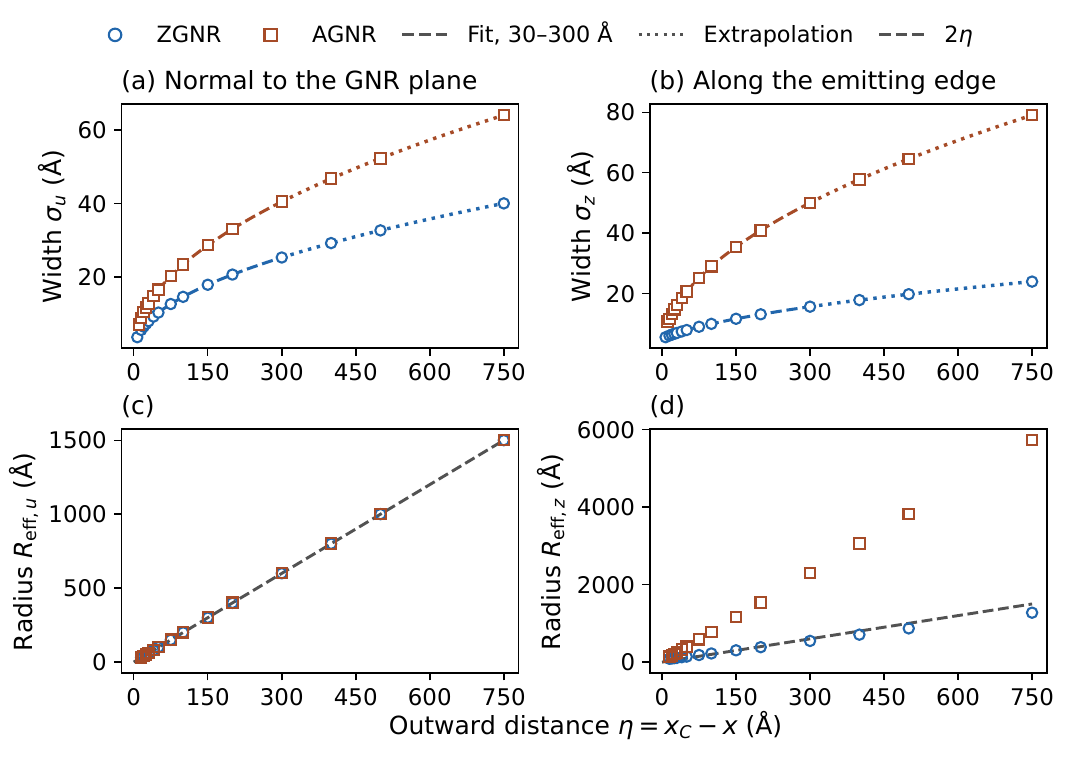}
\caption{
Transverse propagation characteristics of field emission
from bare zigzag and armchair GNRs at 300~K.
(a,b) Amplitude-equivalent widths $\sigma_u$ and $\sigma_z$
in the directions normal to the graphene plane and
parallel to the emitting edge, respectively, as functions
of the outward propagation distance $\eta=x_C-x$.
The widths are calculated from the central second moments
of the corresponding probability distributions,
$\sigma_q^2=2\,\mathrm{Var}(q)$.
Dashed curves represent fits over
$30\leq\eta\leq300$~\AA, and dotted curves represent
their extrapolations.
(c,d) Corresponding effective wavefront radii
$R_{\mathrm{eff},u}$ and $R_{\mathrm{eff},z}$.
The radii are shown where the paraxiality criterion
is satisfied.
The dashed reference lines indicate $R=2\eta$.
}
\label{fig:sigma_R_eta}
\end{figure}

We next examine the transverse propagation characteristics of the emitted electrons. Figures~\ref{fig:sigma_R_eta}(a) and (b) show the amplitude-equivalent widths $\sigma_u(\eta)$ and $\sigma_z(\eta)$ as functions of the outward propagation distance $\eta=x_C-x$. Both widths are calculated from the central second moments of the corresponding probability distributions, as defined in Eq.~\eqref{eq:airy_width}. For $\sigma_u$, we integrate the equilibrium outgoing electron density over one primitive edge unit cell along $z$. Because the equilibrium density repeats from cell to cell along the edge, we use the representative localized outgoing state to characterize spreading in the $z$ direction. We integrate its probability density over $u$ and calculate $\sigma_z$ over one full repeat of the localized state along $z$. This repeat is centered at $z_0$ and spans 161 primitive edge cells, as set by the Bloch-momentum spacing used to construct the state.

The vertical widths obtained from the integrated
equilibrium distributions are nearly identical to
those obtained from the cross-sectional profiles at
$z=z_0$.
This reflects the dominance of the $m=0$ reciprocal
order in the outgoing electronic states.

For both GNRs, the widths increase approximately as
$\sqrt{\eta}$, similarly to the behavior predicted for
a planar free-electron metal emitter under a uniform
electric field.\cite{Tsujino2018}
For the zigzag GNR, the spreading is weaker along $z$
than along $u$.
For the armchair GNR, the spreading is more pronounced
in both directions.

Fitting the calculated widths over
$30\leq\eta\leq300$~\AA\ to
\begin{equation}
 \sigma_q^2(\eta)=A_q+B_q\eta,\qquad q=u,z,
\end{equation}
as shown by the dashed curves in
Fig.~\ref{fig:sigma_R_eta}, we obtain
$B_u=2.14$~\AA\ and $B_z=0.73$~\AA\ for the
zigzag GNR, and $B_u=5.47$~\AA\ and
$B_z=8.31$~\AA\ for the armchair GNR.
The corresponding intercepts are
$A_u=-0.08$~\AA$^2$ and $A_z=27.2$~\AA$^2$
for the zigzag GNR, and
$A_u=0.79$~\AA$^2$ and $A_z=12.6$~\AA$^2$
for the armchair GNR.
The small values of $A_u$ indicate that the vertical
spreading is well described by $\sigma_u^2(\eta)
\simeq B_u\eta$ over the fitting interval.

For comparison, we consider field emission from a planar free-electron metal under a constant extraction field. As derived in Supplementary Sec.~S3, the localized  representation of the outgoing density operator recovers the asymptotic propagation relations obtained in our previous wavepacket models,\cite{Tsujino2018,Tsujino2026}
\begin{equation}
 \sigma^2(\eta)\simeq
 \frac{4\alpha}{eF\sigma_0^2}\eta,
 \qquad
 R_{\mathrm{eff}}(\eta)\simeq2\eta,
\end{equation}
where $\sigma_0=\sqrt{\alpha/d_F}$ is the minimum Gaussian amplitude width and $d_F$ is the characteristic energy scale describing the energy dependence of the tunneling transmission probability.\cite{ForbesDeane2011, Tsujino2018}
For a metal work function of 4.5~eV, the Schottky--Nordheim barrier yields $\sigma_0=4.6$ and 4.8~\AA\ at extraction fields of 4.21 and 3.76~GV/m, respectively, corresponding to the effective extraction fields used for the zigzag and armchair GNRs.

Following this uniform-field propagation relation, we express the calculated spreading coefficients $B_q$ in terms of Gaussian-equivalent initial widths $\sigma_{0,\mathrm{eff},q}$:
\begin{equation}
 B_q=
 \frac{4\alpha}
 {eF_{\mathrm{KS}}\sigma_{0,\mathrm{eff},q}^2}.
 \label{eq:wavepacket_sigma0_effective}
\end{equation}
For the zigzag GNR, we obtain $\sigma_{0,\mathrm{eff},u}=4.1$~\AA\ and $\sigma_{0,\mathrm{eff},z}=7.0$~\AA. The larger effective width along $z$ corresponds to the weaker spreading in this direction. For the armchair GNR, the corresponding values are $\sigma_{0,\mathrm{eff},u}=2.7$~\AA\ and
$\sigma_{0,\mathrm{eff},z}=2.2$~\AA, reflecting the stronger spreading, particularly along the electron-emitting edge.

The effective vertical width of the zigzag GNR is thus comparable to that of the planar-metal reference, whereas its effective width along $z$ is approximately 1.5 times as large.
In contrast, both effective widths of the armchair GNR are  smaller than the corresponding planar-metal value.

Figures~\ref{fig:sigma_R_eta}(c) and (d) show the effective wavefront radii normal to the GNR plane and along the emitting edge, respectively. For both GNRs, $R_{\mathrm{eff},u}$ closely follows the uniform-field reference $2\eta$. Along the edge, $R_{\mathrm{eff},z}$ for the localized zigzag state increases approximately linearly and falls below $2\eta$ at larger distances. For the localized armchair state, $R_{\mathrm{eff},z}$ is about four times $R_{\mathrm{eff},u}$ at $\eta=$750 \AA. 

Another interesting difference between the two GNRs is the energy distribution of the emitted electrons (Supplementary Fig.~S5). Owing to the weak dispersion of the emitting band near $\Gamma$ and the proximity of its minimum to the Fermi level, the zigzag GNR exhibits a substantially narrower emission-weighted energy distribution than the armchair GNR.
The energy standard deviations calculated for the selected emitting bands are 17 and 77~meV at 300~K and 2.3 and 71~meV at 0~K for the zigzag and armchair GNRs, respectively. 
For the zigzag GNR, the increase in the energy width with temperature originates predominantly from the thermal occupation of states above the Fermi level.

Including additional emission channels increases the energy standard deviations to 28 and 92~meV at 300~K and 23 and 85~meV at 0~K for the zigzag and armchair GNRs, respectively.
For the zigzag GNR, however, approximately 99.99\% of the calculated emission originates from the selected spin-down band~29, and the increase in the energy standard deviation is predominantly due to a weak spectral contribution approximately 2.1~eV below the Fermi level.
Although convergence with respect to the included bands and momentum intervals remains to be established, these results suggest the potential of bare zigzag graphene edges as electron sources with a narrow intrinsic energy distribution. Atomic-scale edge disorder and electron scattering may introduce additional energy broadening in actual emitters.

Huang et al.\cite{huang2005} previously predicted a narrow energy distribution for field emission from bare zigzag graphitic ribbon arrays, with a peak width of $\sim$60~meV.
In Ref.~\onlinecite{diehl2020clean}, Diehl et al. experimentally observed energy distributions with a FWHM of 150~meV at room temperature from thoroughly cleaned graphene edges.
Although a direct quantitative comparison is complicated by the different field strengths, temperatures, and definitions of the energy width, these earlier results are consistent with the narrow energy distributions obtained here.

\section{Summary}
\label{sec:summary}

We have investigated the electronic states and field-emission properties of bare zigzag- and armchair-edge GNRs using DFT by matching the DFT-derived vacuum wavefunctions to outgoing Airy-wave solutions.
With this approach, DFT-derived wavefunctions provide microscopic input to our earlier paraxial propagation models for field-emitted electrons, replacing the phenomenologically assumed atomic-orbital profiles.\cite{Tsujino2018,Tsujino2026}

Although the KS orbitals are not, in general, identical to the electron-removal amplitudes (Dyson orbitals) of the interacting many-electron system, they can serve as microscopic approximations to the field-emitting electronic states within an effective single-particle description.\cite{Duffy1994,Haags2025}

We found that the two edge geometries have distinct electronic states contributing to field emission.
For the bare zigzag GNR, a spin-polarized, $\sigma$-like state originating from the unsaturated in-plane carbon bonds is strongly localized near the emitting edge and shifts toward the Fermi level under the electron extraction field.
The orbital character of this state is distinct from that of the well-known, nearly flat $\pi$-derived zigzag edge band predicted by early tight-binding calculations.
\cite{Fujita1996,Nakada1996}
The identification of the dangling-bond state as an important field-emission channel is consistent with earlier first-principles studies of bare zigzag graphitic ribbons.~\cite{Tada2002,Araidai2004}
The spin-polarized configuration of the bare zigzag GNR is energetically favored over the spin-unpolarized configuration both with and without the extraction field. However, the existence of a weakly dispersive $\sigma$-like state localized near the emitting edge and lying close to the Fermi level under the applied extraction field does not require spin polarization.
In contrast, for the bare armchair GNR, the emitting state near $\Gamma$ is predominantly $\pi$-like, extends into the ribbon, and remains close to the Fermi level with and without the applied field.

The calculated $k_z$ dependence of the field-emission strength for the armchair GNR demonstrates the importance of both the intrinsic field-emission strength of the individual Bloch states and the electronic occupations in determining the dominant emitting states.
We found that the highest occupied band at $\Gamma$ (band~47) dominates the emission from the two investigated bands at both 0 and 300~K.
The next higher-energy band at $\Gamma$ (band~48) exhibits preferential emission from states at finite $k_z$. 
However, its contribution to the combined emission remains small because the states with large intrinsic emission strengths lie well above the Fermi level.

At the outer classical turning plane, the calculated electron density profiles normal to the graphene plane are approximately seven times as wide as the reference profiles obtained from the projected hydrogenic $2p$ orbitals used in our earlier model of two-dimensional film-edge emitters. The corresponding momentum distributions normal to the GNR plane are substantially narrower, even though the DFT wavefunctions near the carbon atoms and the hydrogenic $2p$ orbitals have similar local spatial scales.

Using the propagation relation for a planar free-electron metal, we inferred Gaussian-equivalent initial widths from the calculated spreading rates. Normal to the graphene plane, these widths are $4.1$~\AA\ for the zigzag GNR and $2.7$~\AA\ for the armchair GNR. The zigzag value is comparable to the planar-metal value, whereas the armchair value is substantially smaller. \cite{Tsujino2018, Tsujino2026} Along the emitting edge, applying the same analysis to the representative localized outgoing states gives $7.0$~\AA\ for the zigzag GNR and $2.2$~\AA\ for the armchair GNR. The larger Gaussian-equivalent widths of the zigzag GNR correspond to its slower calculated spreading in both directions. These results have implications for the application of two-dimensional film-edge emitters as high-brightness electron sources.

The zigzag GNR also exhibits a substantially narrower energy distribution of the emitted electrons than the armchair GNR.
The narrow energy distribution of electrons emitted from bare zigzag edges is consistent with earlier first-principles predictions.\cite{Tada2002, Araidai2004, huang2005}
At 300~K, the calculated energy standard deviations are 17 and 77~meV for the selected emitting bands of the zigzag and armchair GNRs, respectively.
Including additional emission channels increases these values to 28 and 92~meV, respectively, within the investigated momentum intervals.
These results further support the potential of bare zigzag graphene edges as electron sources with a narrow intrinsic energy distribution.

An important extension of the present study is to investigate how the field-emission properties depend on the ribbon width, as well as how they are modified by structural relaxation, edge reconstruction, atomic-scale edge disorder, and chemical termination or molecular adsorption.\cite{Koskinen2008, Araidai2004, Gao2019, Gao2020}
In particular, the strongly localized $\sigma$-like emitting state of the bare zigzag GNR may be less sensitive to the ribbon width than the more spatially extended $\pi$-like emitting state of the armchair GNR.
The absence of a pronounced nodal structure in the field-emission pattern and the narrow energy distributions observed from thoroughly cleaned graphene by Diehl \textit{et al.}\cite{diehl2020clean} are of interest in light of the $\sigma$-like orbital character and weak energy dispersion of the emitting state identified for the bare zigzag GNR. These observations motivate further investigation of the relationship between the atomic and chemical structure of the emitting edge and the spatial and energy distributions of the emitted electrons.

The effects of the dielectric environment and interlayer coupling in supported and multilayer two-dimensional materials are also of interest, as these factors may modify not only the field-emission current but also the spatial, momentum, and energy distributions and coherence properties of the emitted electrons.

The present approach could also be extended to incorporate long-range electronic correlations, which have been shown to give rise to an image-like potential within the Kohn--Sham framework for metal surfaces,\cite{Eguiluz1992} and to investigate their influence on the tunneling barrier and the resulting spatial and momentum distributions of the emitted electrons.

\begin{acknowledgments}
This work was partially supported by the Swiss National
Science Foundation (No.~200021 212748).
We thank Takatoshi Yamada for helpful discussion on graphene and GNRs,  Alireza Nojeh for helpful
discussions on the validity of DFT, Toshiharu Higuchi for discussions on DFT and TD-DFT of graphene, and Andreas Kyritsakis for discussions on DFT of graphene under electric field. 
\end{acknowledgments}

\section*{Data Availability Statement}

The dataset supporting this study is openly available on Zenodo at https://doi.org/10.5281/zenodo.24835683.

%\nocite{*}
\bibliography{references}% Produces the bibliography via BibTeX.

\end{document}